\documentclass[twocolumn,floatfix,superscriptaddress,amsmath,amssymb,aps,pre, 10pt]{revtex4-2}

\usepackage{graphicx} 
\usepackage{hyperref} 
\hypersetup{pdfpagemode=UseNone}
\hypersetup{colorlinks=true}
\hypersetup{citecolor=blue}
\hypersetup{linkcolor=blue}
\hypersetup{urlcolor=blue}
\usepackage{cleveref}
\usepackage{amsmath}
\usepackage{bbm}
\usepackage{tikz}
\usetikzlibrary{arrows.meta, positioning}
\usepackage[compat=0.6]{yquant}
\yquantset{register/default name=$\reg_{\idx}$}
\usepackage{physics}
\usepackage{algorithm}
\usepackage{algorithmic}

\date{August 2026}

\begin{document}

\title{Quantum Hardware Measurement Experiments for the Lattice Boltzmann Method}

\author{Melvina Quartey}
\email{quartm2@rpi.edu}
\affiliation{Quanscient Oy, Peltokatu 34, 33100 Tampere, Finland}
\affiliation{Rensselaer Polytechnic Institute, 110 8th Street
Troy, NY 12180}

\author{Oskari Kerppo}
\email{oskari.kerppo@quanscient.com}
\affiliation{Quanscient Oy, Peltokatu 34, 33100 Tampere, Finland}

\author{Ossi Niemimäki}
\affiliation{Quanscient Oy, Peltokatu 34, 33100 Tampere, Finland}

\author{William Steadman}
\affiliation{Quanscient Oy, Peltokatu 34, 33100 Tampere, Finland}

\author{Lucy T. Zhang}
\affiliation{Rensselaer Polytechnic Institute, 110 8th Street
Troy, NY 12180}

\author{Valtteri Lahtinen}
\affiliation{Quanscient Oy, Peltokatu 34, 33100 Tampere, Finland}
\affiliation{School of Engineering Science, Lappeenranta–Lahti University of Technology, P.O. Box 20, 53851, Lappeenranta, Finland}

\begin{abstract}
Quantum algorithms for computational fluid dynamics can encode a lattice field in a number of qubits logarithmic in the number of sites, but reading out the full field requires a number of measurements that grows exponentially with the size of the register. We avoid this bottleneck by measuring a global observable, the acoustic energy, which in the quantum one-step simplified lattice Boltzmann method (QOSSLBM) is diagonal in the computational basis and can be estimated from post-selected shots. We derive the shot-noise variance of the estimator, implement multistep evolution with dynamic circuits, and run the pipeline on noiseless simulators and on IBM Heron processor, IQM Emerald, and Quantinuum System Model H2 hardware for two-dimensional lattices of up to $64\times64$ sites. In the absence of hardware noise, the variance model predicts the spread of the estimate to $0.3\%$. For a single-site initial pulse, the shot cost is independent
of lattice size, while the two-qubit gate count grows only logarithmically with the number of sites. On hardware, every noisy backend underestimates the energy, in the direction of the fully depolarized state. The bias ranges from $-1.4\%$ on the smallest lattice to $-33\%$ at the larger lattices across trapped-ion and superconducting processors. Dynamic circuits advance the state, and we demonstrate this for up to three time steps, but post-selection significantly raises the shots needed for a fixed accuracy between one and three steps.
\end{abstract}

\maketitle

\section{Introduction}
\label{sec:intro}
Computational fluid dynamics (CFD) is a powerful tool for predicting continuum flow from the governing partial differential equations (PDEs) of fluid mechanics. Its applications range from small- to large-scale simulations in relevant fields such as automotive, aerospace, and climate modeling. Despite decades of progress in classical algorithms and high-performance computing, many industrially relevant regimes and scales remain extremely demanding~\cite{Slotnick2014CFDV2}. Turbulence, for example, requires resolving a wide range of spatial and temporal scales, with the computational cost growing steeply with the Reynolds number~\cite{Pope2000, Moin1998}.

Quantum computing has been proposed as a longer-term route to alleviate the memory and throughput bottlenecks of high-fidelity CFD simulations~\cite{Givi2020, Succi2023}. An $n$-qubit register can, in principle, encode an exponentially large input vector, motivating a broad
family of quantum algorithms for PDEs and CFD. These include quantum linear-system approaches~\cite{Harrow2009, Berry2014, Montanaro2016, Liu2021}, variational methods~\cite{Lubasch2020, Jaksch2023, BravoPrieto2023}, quantum lattice-gas models~\cite{Meyer1996, Yepez2001}, and quantum formulations of the lattice Boltzmann method (QLBM)~\cite{Mezzacapo2015, Budinski2021, Sanavio2024}. Among these, QLBM is appealing because streaming maps naturally onto quantum walks, and the collision operator is local~\cite{Succi2015, Todorova2020, Budinski2021}. 

A practical obstacle for time-dependent quantum CFD is that algorithmic progress alone is not enough. Two end-to-end costs dominate near-term implementations. First, advancing through many time steps without repeatedly measuring and classically re-encoding the full field is necessary if any asymptotic advantage is to survive~\cite{Aaronson2015, Succi2023, Schalkers2024encoding}.
Second, recovering a full macroscopic field via quantum state tomography is
prohibitively expensive: informationally complete tomography requires a number of measurement settings that grows exponentially with the number of qubits, and is already impractical for modest registers~\cite{Haah2017, ODonnell2016, Haffner2005}. Even when the simulation state can be prepared, the readout step can erase the intended benefit of a compact quantum encoding.
This observation motivates a change of objective. In many engineering and physical applications, the full field is not the ultimate quantity of interest. Global or reduced observables such as energies, forces, or integrated coefficients often suffice~\cite{Giles2000, Clader2013, Huang2020}. In linear acoustics, for example, the acoustic energy is a natural choice. It is a function of the macroscopic density and velocity fluctuations and, in an amplitude-encoded QLBM state, corresponds to a diagonal observable that can be estimated from computational-basis measurements after post-selection on ancilla registers~\cite{BastidaZamora2026}. In that setting, the shot complexity is controlled by the variance of the estimator rather than by the reconstruction of every lattice amplitude. Some recent works have focused on extracting the lift and drag forces \cite{Jennings2026End, schalkers2025momentumexchangemethodquantum, bakker2024quantumcarlemanlinearizationlattice}, statistical properties of velocity fields \cite{goldack2026computingstatisticalpropertiesvelocity}, or limited tomography schemes of the full field solutions \cite{ray2026quantumlatticeboltzmannsolutions}.

In this work, we build on the quantum one-step simplified lattice Boltzmann method (QOSSLBM)~\cite{BastidaZamora2026} and examine the feasibility of measuring two-dimensional acoustic energy on quantum hardware. Our focus is not on developing a novel algorithm or encoding, but rather on the experimental verification of the acoustic energy measurement pipeline needed to turn QOSSLBM into an end-to-end experiment. Our main contributions are: the implementation of a shot-based energy estimator on two-dimensional lattices, validated against classical and statevector references; a framework for multistep advancement with dynamic circuits; formulations for shot-noise and variance quantification; and a state-of-the-art benchmark of the effects of device noise on the estimated energy.

The remainder of the paper is organized as follows. Section~\ref{sec:method} reviews the QOSSLBM encoding and the relevant acoustics model. Section~\ref{sec:algorithm} describes the variance of the acoustic energy estimator and the dynamic-circuit time-stepping scheme. Section~\ref{sec:results} presents simulator and hardware results. We conclude in Section~\ref{sec:conclusion}.

\section{QOSSLBM and Acoustic Energy Measurement} 
\label{sec:method}


We briefly review the QOSSLBM introduced in ~\cite{BastidaZamora2026} and define the
shot-based acoustic-energy measurement that forms the core of our experiments.
A detailed derivation of the underlying classical one-step simplified LBM
(OSSLBM) and of the quantum subroutines is given in
~\cite{BastidaZamora2026}; here we retain only what is needed to
interpret the circuits and measurement outcomes.

\subsection{From LBM to QOSSLBM}
\label{sec:method-qosslbm}

The lattice Boltzmann method evolves a set of discrete-velocity distribution
functions $\{f_{\alpha}\}$ on a regular lattice. With the Bhatnagar--Gross--Krook
(BGK) collision model, a time step consists of a local collision toward
equilibrium followed by streaming along the discrete velocities
$\mathbf{c}_{\alpha}$~\cite{kruger2017lattice}. Macroscopic fields such as density
and momentum are recovered as moments of $\{f_{\alpha}\}$.

The OSSLBM ~\cite{Qin2022AOneStep} rewrites this
collide-and-stream process so that the update can be expressed directly in terms
of macroscopic fields, with distribution functions appearing only as an
intermediate construct. QOSSLBM~\cite{BastidaZamora2026} is the corresponding
quantum algorithm. Relative to earlier QLBM formulations that amplitude-encode
the full set of distributions~\cite{Budinski2021, Budinski2022Quantum}, QOSSLBM encodes
the macroscopic fields in the amplitudes, applies a local collision map from
fields to distributions, propagates those distributions, and integrates back to
updated macroscopic fields. For linear physics, the collision map is a fixed
matrix and admits an efficient unitary embedding.

A single QOSSLBM time step acts on three quantum registers:
\begin{itemize}
    \item a lattice register $q$ of $n(q)=\log_2 N$ qubits indexing the $N$
    lattice sites;
    \item a superposition register $s$ that stores the macroscopic field (and,
    transiently, distribution) amplitudes in superposition over the lattice;
    \item an ancilla register $a$ used to embed non-unitary subroutines
    (collision, integration, and boundary condition operations).
\end{itemize}
The size of the ancilla register is independent of $N$ and is set by the circuit embedding and
lattice model. Because the collision and integration maps are non-unitary in
general, amplitude leaks into ancilla subspaces. Meaningful macroscopic data sit
within a successful ancilla outcome, so subsequent readout is performed with
post-selection on $a$.

In this work we use the Tau1 (single time-level) specialization of QOSSLBM on a
D2Q9 lattice for two-dimensional linear acoustics~\cite{BastidaZamora2026}. The
full two-level OSSLBM construction is not required for the measurement study
below; when we later advance multiple steps, each step reuses the same
collide--propagate--integrate block, with ancilla cleanup between steps deferred
to Sec.~\ref{sec:algorithm}.

\subsection{Linear acoustics on the lattice}
\label{sec:method-acoustics}

Linear acoustics describes small-amplitude sound waves in a quiescent medium.
Neglecting viscosity and thermal conduction at leading order, the fluctuating
density $\rho$ and particle velocity $\mathbf{u}=(u_1,u_2)$ obey the linearized
continuity and momentum equations, with acoustic pressure
$p=c_s^2\rho$~\cite{rienstra1992introduction}. In this setting these
fluctuations are the macroscopic fields encoded by QOSSLBM, and the equilibrium
distributions are linear in $(\rho,\mathbf{u})$~\cite{BastidaZamora2026}. The
corresponding collision matrix $C$ is therefore constant in space and time, which
keeps the quantum collision block identical at every lattice site and every step.

As an initial condition, we take a single-site density pulse at rest,
\begin{equation}
    \rho(\mathbf{x},t_0) = A\,\delta_{\mathbf{x},\mathbf{x}_0},
    \quad
    \mathbf{u}(\mathbf{x},t_0)=\mathbf{0},
    \label{eq:delta-pulse}
\end{equation}
where $\delta_{\mathbf{x},\mathbf{x}_0}$ is the Kronecker delta on the lattice
($1$ at $\mathbf{x}=\mathbf{x}_0$ and $0$ elsewhere. Here, $A=1$ and
$\mathbf{x}_0$ is the lattice origin. In lattice units this is the narrow-pulse limit of the Gaussian pulse used for statevector validation of QOSSLBM acoustics in Ref.~\cite{BastidaZamora2026}, and we choose it for the simplicity of the initial state. Hardware experiments in Sec.~\ref{sec:results} use a square periodic lattice, e.g., $N=4\times 4$, for which $n(q)=4$, while larger lattices are retained for classical and statevector reference comparisons. Lattice units are used throughout; the lattice speed of sound enters as $c_s^2=1/3$ for D2Q9.

\subsection{The Quantum Circuit and The Acoustic Energy Observable}
\label{sec:method-circuit}

\begin{figure}[t]
\centering
\resizebox{\columnwidth}{!}{%
\begin{tikzpicture}
\begin{yquant}
    qubits {$q$} q;
    qubits {$s$} s;
    qubits {$a$} a;
    box {State Prep} (q,s);
    box {Collision} (s,a);
    box {Propagation} (q,s);
    box {Integration} (s,a);
    box {Measure} (s,a);
\end{yquant}
\end{tikzpicture}%
}
\caption{Schematic quantum circuit for one QOSSLBM time step and
    computational-basis measurement of the superposition register $s$ and
    ancilla register $a$. Lattice qubits $q$ need not be measured when the
    observable is integrated over the full domain.}
\label{fig:one-step-circuit}
\end{figure}
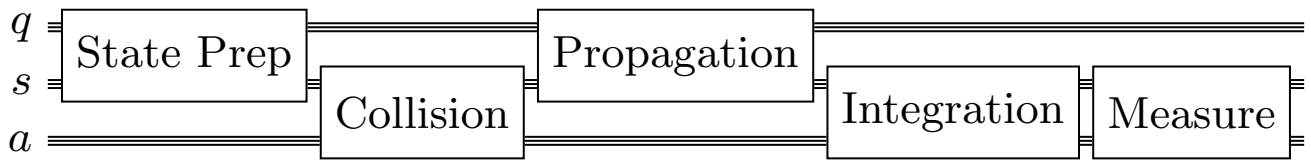

Figure~\ref{fig:one-step-circuit} sketches the circuit for a single time step
followed by measurement. After state preparation of the macroscopic fields on
$(q,s)$, the QOSSLBM block applies collision, propagation, integration, and
boundary handling. The ancilla register is then measured together
with the superposition register $s$. We do not reconstruct the full field on $q$:
for domain-integrated observables it is sufficient to read $s$ after
post-selecting a successful ancilla outcome.

Let $\ket{\psi}$ denote the (subnormalized) state of the macroscopic encoding
after the step, restricted to the successful ancilla subspace and written in the
computational basis of $s$. Distinct bitstrings of $s$ label the density and
velocity blocks of the encoding. We write
\begin{align}
    p_{\rho} &= P(\text{success and density block}), \label{eq:p-rho} \\
    p_{u} &= P(\text{success and velocity block}), \label{eq:p-u} \\
    p_{s} &= P(\text{success}) = p_{\rho}+p_{u}+p_{o}, \label{eq:p-s}
\end{align}
where $p_{o}$ collects any residual outcomes within the successful branch but outside the physical blocks. This should have a probability of zero in the absence of noise. Here, ``success'' means that all measured ancilla bits match the accepted flag value. Failed shots do not contribute to the energy estimate.

Following Ref.~\cite{rienstra1992introduction}, the acoustic energy over a
subdomain $S$ is the quadratic function
\begin{equation}
    E(S)
    =
    \frac{1}{2}
    \sum_{x\in S}
    \Bigl(
        c_{\mathrm{phys}}^{2}\,\rho^{2}(x)
        +
        u_1^{2}(x)
        +
        u_2^{2}(x)
    \Bigr).
    \label{eq:acoustic-energy}
\end{equation}
When $S$ is the full lattice and the fields are amplitude-encoded as in QOSSLBM,
$E$ corresponds to a diagonal operator $\hat{E}$ on the $s$ register, with
eigenvalues $c_{\mathrm{phys}}^{2}/2$ on density outcomes and $1/2$ on velocity
outcomes~\cite{BastidaZamora2026}. Estimating $\langle\hat{E}\rangle$ therefore
requires only computational-basis measurements of $s$, together with ancilla
post-selection.

In practice the prepared macroscopic state carries an overall scale factor
arising from normalization of the initial encoding and from amplitude diffusion
into ancilla subspaces during non-unitary embeddings. Denoting this factor by
$\mathsf{s}$ (so that physical field amplitudes are recovered after accounting
for $\mathsf{s}^{2}$), a convenient shots-based estimator is
\begin{equation}
    \hat{E}
    =
    \mathsf{s}^{2}\,
    \hat{p}_{s}\,
    \hat{G},
    \qquad
    \hat{G}
    =
    \frac{1}{2}
    \frac{
        c_{\mathrm{phys}}^{2}\,\hat{p}_{\rho}
        +
        \hat{p}_{u}
    }{
        \hat{p}_{s}
    }
    \quad
    (\hat{p}_{s}>0),
    \label{eq:energy-estimator}
\end{equation}
where hats denote frequencies estimated from $n$ shots. 

    It is important to note that $\hat{E}$ is an unbiased
estimator of the ideal energy only in the absence of hardware noise, and that this noise is a separate error channel from shot noise.
Section~\ref{sec:algorithm} quantifies the shot noise variance of
Eq.~\eqref{eq:energy-estimator} and then describes how multiple time steps are linked through dynamic circuits. Section~\ref{sec:results} then benchmarks the estimator on simulators and quantum processors, including error mitigation.

\section{Variance and Timestepping} 
\label{sec:algorithm}

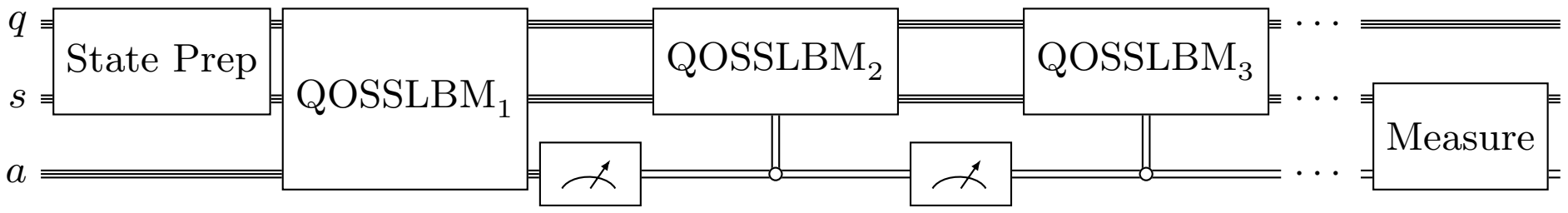
\begin{figure*}[t]
\centering
\begin{tikzpicture}
\begin{yquant}
    qubits {$q$} q;
    qubits {$s$} s;
    qubits {$a$} a;   

    box {$\operatorname{State\ Prep}$} (q,s);
    box {$\operatorname{QOSSLBM}_{1}$} (q,s,a);
    measure a;
    box {$\operatorname{QOSSLBM}_{2}$} (q,s) ~ a;
    measure a;
    box {$\operatorname{QOSSLBM}_{3}$} (q,s) ~ a;
    text {$\cdots$} q, s, a;
    box {$\operatorname{Measure}$} (s,a);
\end{yquant}
\end{tikzpicture}
\caption{Dynamic-circuit time stepping as implemented here. Each QOSSLBM block
acts on the lattice, superposition, and ancilla registers $(q,s,a)$. The full
ancilla register $a$ is measured mid-circuit; the next block is applied only if
all ancilla bits equal the accepted outcome (success), after which $a$ is reset
and reused in the following step. Final measurement of $s$ and $a$ yields the
energy estimate at step $T$.}
\label{fig:dynamic-circuit}
\end{figure*}

The estimator in Eq.~\eqref{eq:energy-estimator} is evaluated from a finite number
of shots. This section quantifies the resulting statistical uncertainty, shows how
to choose the shot budget for a target accuracy, and describes how several QOSSLBM
time steps are chained with dynamic circuits without classical re-encoding of the
macroscopic field.

\subsection{Shot-noise variance of the energy estimator}
\label{sec:variance}

After one QOSSLBM step, each shot yields a computational-basis outcome on the
registers $(s,a)$. Only shots with a successful ancilla outcome contribute to the
energy estimate. On those shots the superposition register falls into the density
block, a velocity block, or a residual block. Equivalently, one may view a single
shot as drawing a random contribution
\begin{equation}
    Y
    =
    \begin{cases}
        \mathsf{s}^{2}\,c_{\mathrm{phys}}^{2}/2 & \text{success and density},\\[0.25em]
        \mathsf{s}^{2}/2 & \text{success and velocity},\\[0.25em]
        0 & \text{otherwise},
    \end{cases}
    \label{eq:single-shot-Y}
\end{equation}
so that the energy estimator is the sample mean
$\hat{E}=N_{\mathrm{shots}}^{-1}\sum_{i=1}^{n} Y_i$.

Let $p_{\rho}$, $p_{u}$, and $p_{s}$ be the ideal probabilities defined in
Eqs.~\eqref{eq:p-rho}--\eqref{eq:p-s}, and write
$\mu=\mathbb{E}[Y]=\langle\hat{E}\rangle$ for the ideal energy. The single-shot
variance is finite and can be expressed from the same probabilities; for the
domain-integrated observable one finds~\cite{BastidaZamora2026}
\begin{equation}
    \mathrm{Var}(Y)
    =
    \Bigl(\tfrac{c_{\mathrm{phys}}^{2}}{2}-\mu\Bigr)^{2} p_{\rho}
    +
    \Bigl(\tfrac{1}{2}-\mu\Bigr)^{2} p_{u}
    +
    \mu^{2}(1-p_{\rho}-p_{u}),
    \label{eq:var-Y}
\end{equation}
where the last term accounts for unsuccessful and residual outcomes (which ideally
contribute zero). The variance of the sample mean then scales as
\begin{equation}
    \mathrm{Var}(\hat{E})
    =
    \frac{\mathrm{Var}(Y)}{N_{\mathrm{shots}}}.
    \label{eq:var-mean}
\end{equation}
An equivalent and convenient factorization uses
$\hat{E}=\mathsf{s}^{2}\,\hat{p}_{s}\,\hat{G}$ from
Eq.~\eqref{eq:energy-estimator}. In that form the uncertainty separates into a \emph{survival} contribution controlled by $p_{s}$ and a \emph{shape}
contribution controlled by the conditional distribution of density versus
velocity among successful shots. Both routes agree for the ideal single-step
state; we use them as cross-checks in the numerical experiments of
Sec.~\ref{sec:results}.

Two practical points follow. First, because failed ancilla outcomes enter as
zeros in Eq.~\eqref{eq:single-shot-Y}, a small success probability $p_{s}$
inflates $\mathrm{Var}(Y)$ relative to $\mu^{2}$ and therefore increases the
shots needed for a fixed relative error. 
Second, when several time steps are chained, a shot is accepted only if the
ancilla readout succeeds after every step. Each step carries a factor of
subnormalization, so $\mathsf{s}$ increases with $T$, while $p_{s}$ falls per step. Thus, the variance formula keeps the same structure; only the probabilities that enter it change.

\subsection{Choosing the number of shots}
\label{sec:shot-budget}

For a target relative accuracy $\varepsilon$ we require the standard error to
satisfy
\begin{equation}
    \sigma_{\hat{E}}
    =
    \sqrt{\mathrm{Var}(\hat{E})}
    \le
    \varepsilon\,\mu.
    \label{eq:rel-error}
\end{equation}
Combining Eqs.~\eqref{eq:var-mean} and~\eqref{eq:rel-error} gives the shot budget
\begin{equation}
    N_{\mathrm{shots}}
    \ge
    \frac{\mathrm{Var}(Y)}{\varepsilon^{2}\mu^{2}}.
    \label{eq:n-shots}
\end{equation}
As noted in Ref.~\cite{BastidaZamora2026}, $\mathrm{Var}(Y)$ is bounded above by
a multiple of $\mu^{2}$ in the ideal setting, which yields the simple sufficient
condition $N_{\mathrm{shots}}\gtrsim\varepsilon^{-2}$. In practice we evaluate
Eq.~\eqref{eq:n-shots} from statevector (or high-shot simulator) estimates of
$(p_{\rho},p_{u},p_{s})$ for the prepared state, then validate empirically by
repeating independent trials and comparing the observed standard error of
$\hat{E}$ to the prediction. Agreement between predicted and measured scatter is
the operational test that the shot-noise model is under control before hardware
noise is considered.

\subsection{Multistep evolution with dynamic circuits}
\label{sec:dynamic}

Advancing $T>1$ time steps by measuring the full macroscopic field and
classically re-encoding it after every step would destroy any prospect of
end-to-end quantum utility. For linear QOSSLBM the preferred alternative is to keep the state coherent across steps and clean the ancilla register in place. Following Ref.~\cite{BastidaZamora2026}, the residual amplitude after each step is concentrated behind the flag ancillas. Figure~\ref{fig:dynamic-circuit} demonstrates this protocol. A mid-circuit measurement of the flag ancillas, together with conditional application of the next QOSSLBM block on the accepted outcome, implements dynamic-circuit time stepping.

\begin{algorithm}[H]
\caption{Shots-based acoustic-energy estimation with dynamic QOSSLBM}
\label{alg:pipeline}
\begin{algorithmic}[1]
\REQUIRE Lattice size $N$, number of steps $T$, shot count $N_{\mathrm{shots}}$, initial fields $(\rho,\mathbf{u})$
\STATE Prepare amplitude encoding of $(\rho,\mathbf{u})$ on registers $(q,s)$; set $a\leftarrow\lvert0\rangle$
\FOR{$t=1$ to $T$}
    \STATE Apply one QOSSLBM step (collision, propagation, integration)
    \IF{$t<T$}
        \STATE Measure ancilla $a$; continue to step $t+1$ only on the accepted outcome
    \ENDIF
\ENDFOR
\STATE Measure $(s,a)$ for $N_{\mathrm{shots}}$ 
\STATE Estimate $\hat{p}_{\rho}$, $\hat{p}_{u}$, $\hat{p}_{s}$ by post-selection on $a$
\STATE Return $\hat{E}=\mathsf{s}^{2}\,\hat{p}_{s}\,\hat{G}$ as in Eq.~\eqref{eq:energy-estimator}
\end{algorithmic}
\end{algorithm}

\subsection{Experimental protocol}
\label{sec:protocol}

\begin{figure}[t]
\centering
\includegraphics[width=\linewidth]{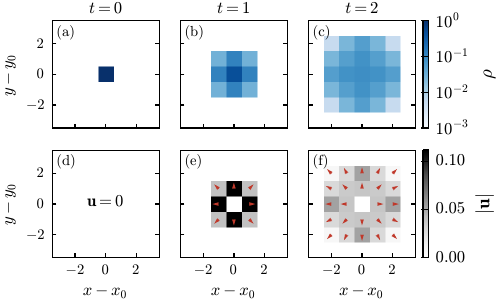}
\caption{Case description: Evolution of density and velocity of a 2D linear acoustics model with a delta function initial conditions.}
\label{fig:evolution}
\end{figure}

Unless otherwise stated, the numerical and hardware experiments in
Sec.~\ref{sec:results} use the following baseline. Figure~\ref{fig:evolution} represents the general experimental case on an arbitrary lattice. The physics model is two-dimensional linear acoustics with the Tau1 D2Q9 QOSSLBM, lattice speed of sound $c_s^{2}=1/3$, and a delta, $\delta$, initial density pulse of the form Eq.~\eqref{eq:delta-pulse} with $\mathbf{u}=\mathbf{0}$ at $t_0$. The primary hardware benchmark is a periodic $4\times4$ lattice ($n(q)=4$) at $T=1$ time step, with $N_{\mathrm{shots}}=1\times10^{4}$ shots per circuit evaluation and repeated trials to estimate empirical standard errors. Multistep tests use the same lattice with dynamic-circuit continuation. Ideal references, $E_{\mathrm{ref}}$, are obtained from statevector simulation of the same circuit; noisy behavior is assessed on classical noisy simulators and on quantum processors. Error-mitigation protocols applied to the hardware data are described together with the corresponding results in
Sec.~\ref{sec:results}.

\section{Noise analysis}
\label{sec:noise}
In this section we consider how the acoustic energy measurement is affected when the state is affected by depolarizing noise. This analysis is not meant to be an exhaustive study of noise and error mitigation. Instead the goal is to estimate how this simple noise source affects the bias in the measurement. The depolarizing noise channel is defined as \begin{align}
    \mathcal{E}_p(\varrho) = (1-p)\varrho + p \mathbbm{1}/d.
\end{align}
The acoustic energy estimator is linear in the outcome probabilities of the computational basis measurement. Thus, we have \begin{align}
    \mathbb{E}[\hat{E}_{noisy}] = (1-p)\hat{E} + p \hat{E}_{unif},  \label{eq:depol-bias}, 
\end{align}
where $\hat{E}_{unif}$ is the expectation value of the measurement for the maximally mixed input state. This causes bias in the outcome and the direction of the bias depends on if $\hat{E}_{unif}$ is greater than $\hat{E}$. We can calculate $\hat{E}_{unif}$ as \begin{align}
    p_s^{unif} &= \frac{1}{2^{n_a}} , \quad G^{unif} = \frac{1}{2}\frac{c^2+2}{2^{n_s}}=\frac{c^2+2}{2^{n_s+1}}, \\
    \hat{E}_{unif} &= \mathsf{s}^2p_s^{unif}G^{unif} = \mathsf{s}^2 \frac{c_{phys}^2 + 2}{2^{n_s + n_a + 1}}.
\end{align}
where $n_a$ is the number of qubits in the ancilla register and $n_s$ is the size of the superposition register.

Giving a detailed account on the effect of individual noise sources to the acoustic energy measurement goes beyond this work. We will use available noise mitigation methods when applicable, and we note that we expect the bias on real hardware to be to the direction of $\hat{E}_{unif}$. The extent of the bias also gives you a rough estimate on the hardware noise, as $\hat{E}_{unif}$ corresponds to the expected acoustic energy measurement on a totally depolarized state.

    \section{Results} 
\label{sec:results}

We organize the results in three stages. First we validate the shot-noise model
of Sec.~\ref{sec:algorithm} in the absence of device noise. We then benchmark
the raw energy estimator across quantum backends. Finally we assess the performance of the algorithm on hardware with lattice size and dynamic timestepping.


\subsection{Shot-noise validation}
\label{sec:results-shotnoise}

\begin{figure}[t]
\centering
\includegraphics[width=\linewidth]{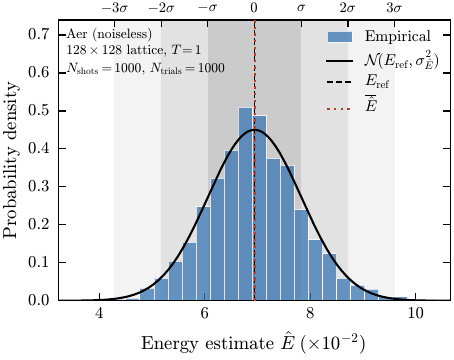}
\caption{Distribution of $\hat{E}$ over $1000$ independent trials of $1000$ shots on the noiseless Aer simulator ($128\times128$ lattice, $T=1$, $\delta$ initial density). The solid curve is the Gaussian
$\mathcal{N}(E_{\mathrm{ref}},\sigma_{\hat{E}}^2)$ with $\sigma_{\hat{E}}=\sqrt{\mathrm{Var}(Y)/N_{\mathrm{shots}}}$; shaded bands mark $\pm1,2,3\,\sigma_{\hat{E}}$. Dashed: $E_{\mathrm{ref}}$; dotted: sample mean.}
\label{fig:shotnoise-hist}
\end{figure}

\begin{figure}[t]
\centering
\includegraphics[width=\linewidth]{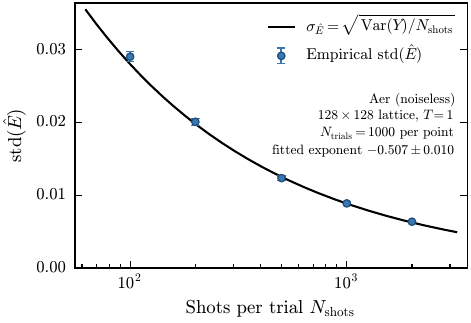}
\caption{Standard deviation of $\hat{E}$ versus shots per trial on the noiseless Aer simulator ($128\times128$ lattice, $T=1$, $1000$ trials per point), compared with the prediction $\sigma_{\hat{E}}=\sqrt{\mathrm{Var}(Y)/N_{\mathrm{shots}}}$ (line). The fitted exponent is $-0.507\pm0.010$.}
\label{fig:shotnoise-theory}
\end{figure}


Before introducing device noise, we test whether the statistical model of Sec.~\ref{sec:variance} accounts for the variance of $\hat{E}$. We run the circuit on the noiseless Aer simulator for a $128\times128$ periodic lattice (22 qubits), one time step and the $\delta$ initial density. The simulator samples the exact output distribution of the circuit, so shot noise is the only source of error. The prediction $\sigma_{\hat{E}}=\sqrt{\mathrm{Var}(Y)/N_{\mathrm{shots}}}$ of Eqs.~\eqref{eq:var-Y}--\eqref{eq:var-mean} therefore contains no free parameter. It is fixed by the ideal probabilities $p_\rho=0.0625$ and $p_u=0.0139$ ($p_s=0.0764$, $p_o=0$) and the scale factor $\mathsf{s}^2=4$, which give $E_{\mathrm{ref}}=0.0694$ and $\mathrm{Var}(Y)=0.0785$ per shot.

Figure~\ref{fig:shotnoise-hist} shows the distribution of $\hat{E}$ over $1000$ independent trials of $1000$ shots each. The sample mean, $0.0695$, lies $0.07\%$ above $E_{\mathrm{ref}}$, so the estimator shows no detectable bias. The empirical standard deviation, $8.89\times10^{-3}$, agrees with the predicted $\sigma_{\hat{E}}=8.86\times10^{-3}$ to $0.3\%$. The shape of the distribution also matches. The fractions of trials within $\pm1$, $\pm2$ and $\pm3\,\sigma_{\hat{E}}$ of $E_{\mathrm{ref}}$ are $70.9\%$, $94.8\%$ and $99.5\%$, comparing closely with $68$-$95$-$99.7$ rule for normal distributions.

Figure~\ref{fig:shotnoise-theory} repeats the test at
$N_{\mathrm{shots}}=100$, $200$, $500$, $1000$ and $2000$, with $1000$ trials
per point. The empirical standard deviation follows the predicted
$N_{\mathrm{shots}}^{-1/2}$ law over the whole range, with a fitted exponent
of $-0.507\pm0.010$. The largest deviation occurs at $100$ shots, as expected, where the shots are fewest, and the distribution is least Gaussian.

These results set the shot budget for the rest of the article. By Eq.~\eqref{eq:n-shots} and with $\mathrm{Var}(Y)/E_{\mathrm{ref}}^2=16.3$, the relative standard error is $4.0/\sqrt{N_{\mathrm{shots}}}$. That is $12.8\%$ at $10^3$ shots and $4.0\%$ at $10^4$ shots, the budget of the hardware runs below. Importantly, the ideal probabilities of the $\delta$ initial density are the same at every lattice size we use: the $4\times4$ circuit gives the same $p_\rho$, $p_u$, $p_s$ and $E_{\mathrm{ref}}$ as the $128\times128$ circuit. $\mathrm{Var}(Y)$, and with it the number of shots needed for a given accuracy, therefore does not grow with the lattice, even though the number of lattice sites grows exponentially with the number of qubits. Finally, the validated $\sigma_{\hat{E}}$ is the yardstick for the hardware results that follow: a deviation of $\hat{E}$ from $E_{\mathrm{ref}}$ well beyond $2\sigma_{\hat{E}}$ cannot be attributed to shot noise and must come from the device.

\subsection{Raw estimator across backends}
\label{sec:results-backends}

\begin{figure}[t]
\centering
\includegraphics[width=\linewidth]{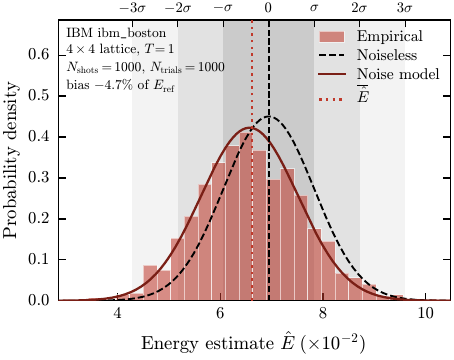}
\caption{Distribution of $\hat{E}$ on the IBM \textit{ibm\_boston} processor ($4\times4$ lattice, $T=1$, $\delta$ initial density, $1000$ trials of $1000$ shots). The dashed curve is the noiseless shot-noise prediction $\mathcal{N}(E_{\mathrm{ref}},\sigma_{\hat{E}}^2)$; the solid curve is the shot-noise distribution of a noise model built from the gate and readout errors in the device calibration recorded at run time. Shaded bands mark $\pm1,2,3\,\sigma_{\hat{E}}$ about $E_{\mathrm{ref}}$. The sample mean (dotted) lies $4.7\%$ below $E_{\mathrm{ref}}$. The sign agrees with Sec.~\ref{sec:noise}: $\hat{E}_{\mathrm{unif}}=0.0182<E_{\mathrm{ref}}=0.0694$ for this circuit.} 
\label{fig:noisy-hist}
\end{figure}

We now execute the primary benchmark circuit ($4\times4$ lattice, $T=1$, $\delta$ initial density, 12 qubits) on noisy backends, without error mitigation of the counts. We first characterize one device in depth, then compare five backends at a fixed budget.

Figure~\ref{fig:noisy-hist} repeats the protocol of Figure~\ref{fig:shotnoise-hist}, $1000$ trials of $1000$ shots, on the IBM \textit{ibm\_boston} processor for the $4\times4$ lattice. The ideal outcome probabilities of the $\delta$ initial density do not depend on the lattice size. The noiseless prediction (dashed) is therefore the same Gaussian that was validated in Figure~\ref{fig:shotnoise-hist}, with $\sigma_{\hat{E}}=8.86\times10^{-3}$, and any difference between the histogram and this curve is due to the device.
Device noise changes the distribution in two ways. First, it shifts it. The mean, $\hat{E}=0.0662\pm0.0003$, lies $4.7\%$ below $E_{\mathrm{ref}}$. The sign agrees with Sec.~\ref{sec:noise}: for this circuit $\hat{E}_{\mathrm{unif}}=0.0182<E_{\mathrm{ref}}=0.0694$, so the noise pulls the estimate down. Second, it widens it. The empirical standard deviation, $1.02\times10^{-2}$, is $15\%$ larger than in the noiseless case. This widening does not require an additional noise process. Noise moves successful shots from density to velocity outcomes ($\hat{p}_\rho$ falls from $0.0625$ to $0.0353$ and $\hat{p}_u$ rises from $0.0139$ to $0.0213$), and velocity outcomes carry three times the weight in Eq.~\eqref{eq:single-shot-Y}. Evaluating Eq.~\eqref{eq:var-Y} with the measured probabilities gives $\sigma_{\hat{E}}=9.82\times10^{-3}$, within $4\%$ ($1.7\sigma$) of the observed width. The shot-noise model of Sec.~\ref{sec:variance} therefore remains valid on hardware; only the probabilities that enter it change. This justifies the error bars of the single-run hardware results that follow, which use the same formula evaluated with each run's own counts. Together, the shift and the widening lower the fraction of trials within $\pm1$, $\pm2$ and $\pm3\,\sigma_{\hat{E}}$
of $E_{\mathrm{ref}}$ from $70.9\%$, $94.8\%$ and $99.5\%$ in Figure~\ref{fig:shotnoise-hist} to $58.7\%$, $90.1\%$ and $99.0\%$.
Finally, a noise model built from the gate and readout errors in the calibration recorded at run time reproduces the shift (solid curve). It predicts $-5.4\%$, consistent with the measured $-4.7\%$ within their combined statistical uncertainty ($1.2\sigma$).

\begin{figure}[t]
\centering
\includegraphics[width=\linewidth]{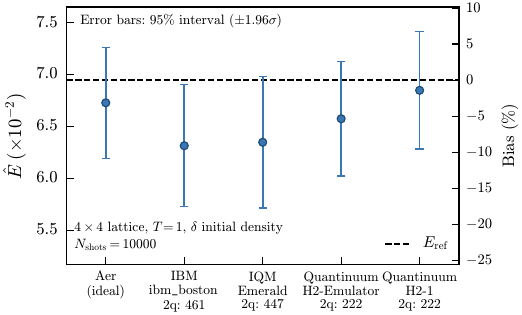}
\caption{Unmitigated acoustic-energy estimates $\hat{E}$ for the baseline circuit ($4\times4$ lattice, $T=1$, $\delta$ initial density, $10^4$ shots per backend) on the noiseless Aer simulator, the Quantinuum H2-Emulator and three quantum processors, compared with the classical reference $E_{\mathrm{ref}}$ (dashed). The right axis gives the relative bias; tick labels give the transpiled two-qubit gate count. Error bars are $95\%$ intervals ($\pm1.96\,\sigma_{\hat{E}}$, shot noise from each run's own counts).}
\label{fig:raw-backends}
\end{figure}

Figure~\ref{fig:raw-backends} and Table~\ref{tab:raw-backends} compare five
backends with a single trial of $10^4$ shots each. They are the noiseless Aer simulator; the Quantinuum H2-Emulator, which samples a noise model of the H2 trapped-ion processor; and three quantum processors: the superconducting IBM \textit{ibm\_boston} and IQM Emerald, and the trapped-ion Quantinuum System Model H2, H2-1~\cite{QuantinuumH21}. On \textit{ibm\_boston} this run uses Pauli twirling and dynamical decoupling. The noiseless simulator returns a bias of $-3.1\pm3.9\%$, within $0.8\sigma$ of $E_{\mathrm{ref}}$. That illustrates the resolution of this budget: a single $10^4$-shot run. All four noisy backends return energies below $E_{\mathrm{ref}}$:
$-9.1\pm4.3\%$ on \textit{ibm\_boston}, $-8.6\pm4.6\%$ on IQM Emerald,
$-5.3\pm4.1\%$ on the H2-Emulator and $-1.4\pm4.2\%$ on H2-1. The Quantinuum circuits need about half as many two-qubit gates as the superconducting ones ($222$ versus $447$--$461$), because all-to-all connectivity removes the SWAP routing required on the superconducting devices. They also show the smallest biases,
and the H2-1 result is consistent with $E_{\mathrm{ref}}$. The common sign agrees with the global depolarizing picture of Sec.~\ref{sec:noise}.
For this circuit
$\hat{E}_{\mathrm{unif}}=\mathsf{s}^2(c_{\mathrm{phys}}^2+2)/2^{n_s+n_a+1}=0.0182$
lies below $E_{\mathrm{ref}}=0.0694$, so Eq.~\eqref{eq:depol-bias} predicts a
downward bias on every backend, as observed.

\begin{table*}[t]
\centering
\caption{Raw acoustic energy measurement results summary to accompany Figure \ref{fig:raw-backends} ($4\times4$, $T=1$, $\delta$ initial density, $10^4$ shots). Uncertainties are $1\sigma$ shot-noise standard errors from each run's counts. DD: dynamical decoupling.}
\label{tab:raw-backends}
\begin{tabular}{lrcccl}
\hline
Backend & 2q & $\hat{E}$ & Bias (\%) & $\hat{p}_s$ & Notes \\
\hline
Exact (LBM) & -- & $E_{\mathrm{ref}}=6.9444\times10^{-2}$ & -- & $0.0764$ & classical reference \\
Aer (noiseless) & -- & $(6.73\pm0.27)\times10^{-2}$ & $-3.14\pm3.94$ & $0.0751$ & -- \\
IBM ibm\_boston & 461 & $(6.31\pm0.30)\times10^{-2}$ & $-9.09\pm4.32$ & $0.0766$ & DD, twirling \\
IQM Emerald & 447 & $(6.35\pm0.32)\times10^{-2}$ & $-8.61\pm4.64$ & $0.0878$ & -- \\
Quantinuum H2-Emulator (noisy emulator) & 222 & $(6.57\pm0.28)\times10^{-2}$ & $-5.34\pm4.05$ & $0.0853$ & -- \\
Quantinuum H2-1 & 222 & $(6.85\pm0.29)\times10^{-2}$ & $-1.41\pm4.15$ & $0.0791$ & -- \\

\end{tabular}
\end{table*}
\subsection{Scaling with lattice size and time steps}
\label{sec:results-scaling}

\begin{figure}[t]
\centering
\includegraphics[width=\linewidth]{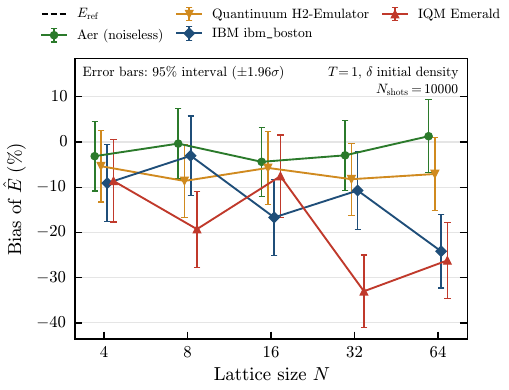}
\caption{Relative bias of the unmitigated estimator $\hat{E}$ versus lattice
size $N$ ($N\times N$ lattice, $T=1$, $\delta$ initial density,
$10^{4}$ shots), on various backends. The register
grows from 12 to 20 qubits ($n_q = 8 + 2\log_2 N$) while $E_{\mathrm{ref}}$
is the same at every $N$ (dashed line at zero bias). Error bars are $95\%$ intervals ($\pm1.96\,\sigma_{\hat{E}}$) from
each run's own counts.}
\label{fig:scale-lattice}
\end{figure}

\begin{figure}[t]
\centering
\includegraphics[width=\linewidth]{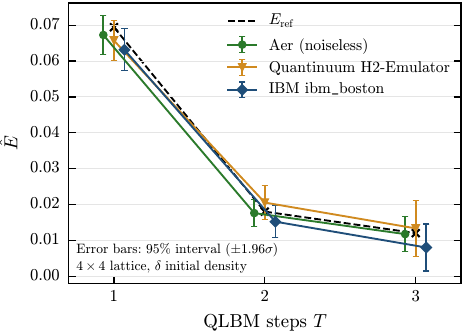}
\caption{Multistep dynamic-circuit runs: $\hat{E}$ versus the
number of QLBM steps $T$ on the $4\times4$ lattice ($\delta$ initial density),
compared with the classical reference $E_{\mathrm{ref}}(T)$ (dashed, crosses).
Runs use $10^{4}$ shots at $T=1$ and $2\times10^{4}$ shots at $T=2,3$. Error bars are $95\%$ intervals ($\pm1.96\,\sigma_{\hat{E}}$) from
each run's own counts.}
\label{fig:scale-steps}
\end{figure}

We finally vary the two parameters that set the size of the problem: the number of lattice sites and the number of time steps.

\subsubsection{Lattice size.}
Figure~\ref{fig:scale-lattice} shows the relative bias for $N\times N$ lattices from $N=4$ to $N=64$ at $T=1$, on the noiseless Aer simulator, the Quantinuum H2-Emulator, IBM \textit{ibm\_boston} and IQM Emerald. Over this range, the number of lattice sites grows from $16$ to $4096$, while the register grows by only one qubit per doubling of $N$, from $12$ to $20$. The ideal outcome probabilities of the $\delta$ initial density are identical at every $N$. $E_{\mathrm{ref}}$ and the shot-noise resolution, about $4\%$ at $10^4$ shots, are therefore the same for every point, and any trend with $N$ must come from the device. The
noiseless simulator stays within $1.1\sigma$ of $E_{\mathrm{ref}}$ at every lattice size. On the H2-Emulator, the bias is roughly constant, between $-5\%$ and $-9\%$. For superconducting devices, the bias increases with the lattice. It goes from $-9\%$ at $N=4$ to $-24\%$ at $N=64$ on \textit{ibm\_boston} ($5.8\sigma$), and from
$-9\%$ to $-33\%$ and $-26\%$ at $N=32$ and $64$ on IQM Emerald. The trend, however, is not monotonic. For example, IQM shows $-19\%$ at $N=8$ but $-8\%$ at $N=16$. This can be attributed to the different qubit layouts being selected for each run. Every noisy point lies below $E_{\mathrm{ref}}$. That agrees with Sec.~\ref{sec:noise}: $\mathsf{s}^2$, $n_s$ and $n_a$ do not depend on $N$, so $\hat{E}_{\mathrm{unif}}=0.0182$ lies below $E_{\mathrm{ref}}$ at every lattice size. The trend follows the cost of the circuit. Since the lattice register adds only two qubits per doubling of both axes, the transpiled two-qubit gate count grows slowly with $N$: from $461$ to $855$ on \textit{ibm\_boston}, from $447$ to $716$ on IQM Emerald and from $222$ to $318$ on the H2-Emulator. That is less than a
factor of two for a $256$-fold increase in lattice sites. Where the gate count and the error per gate are largest, the bias grows the most. On the emulator, which needs the fewest gates, it stays flat. The shot budget for a given statistical accuracy is thus independent of $N$, but the systematic error of the raw estimator grows with circuit size.

\subsubsection{Time steps.}
Figure~\ref{fig:scale-steps} shows $\hat{E}$ after $T=1$, $2$ and $3$ steps on the $4\times4$ lattice, using the dynamic-circuit scheme of
Sec.~\ref{sec:dynamic}. The ancillas are measured and reset after every step, so the register stays at $12$ qubits for all $T$, while the circuit grows linearly with $T$ (on the H2-Emulator, $222$, $484$ and $746$ two-qubit gates). The reference energy falls from $E_{\mathrm{ref}}=0.0694$ at $T=1$ to $0.0180$ and $0.0120$ at $T=2$ and $3$. The noiseless simulator tracks it within $0.8\sigma$ at every step ($-3.1\%$, $-2.2\%$ and $-2.3\%$), which validates the mid-circuit measurement, conditional continuation, and reset end-to-end. The circuits also execute on hardware. At $T=2$, \textit{ibm\_boston} returns $\hat{E}=0.0152\pm0.0023$ and the H2-Emulator $0.0205\pm0.0025$, against $E_{\mathrm{ref}}=0.0180$; at $T=3$ they return $0.0080\pm0.0033$ and $0.0133\pm0.0040$, against $E_{\mathrm{ref}}=0.0120$ (one standard error). These correspond to relative deviations of $-16\%$ and $+14\%$ at $T=2$ and $-33\%$ and $+11\%$ at $T=3$, all within $1.3$ standard errors of $E_{\mathrm{ref}}(T)$: at this shot count the multistep hardware results are statistically consistent with the reference.
The width of these error bars is the main practical limitation of multistep estimation. A shot contributes to $\hat{E}$ only if the ancilla outcome is accepted after every step, so the success probability falls from $p_s=0.076$ at $T=1$ to $0.0052$ and $0.0011$ at $T=2$ and $3$. $\mathrm{Var}(Y)/E_{\mathrm{ref}}^2$ grows accordingly, from $16$ to $252$ and $946$. Even with $20,000$ shots, the noiseless relative standard error rises from $4\%$ to $11\%$ and $22\%$. This is the result of the compounded effect of post-selection at each timestep: holding the $4\%$ relative standard error takes a $10^{4}$ shot-budget at $T=1$ and about $6\times10^{5}$ at $T=3$.
The cost of post-selection, already a factor $16$ at one step
(Sec.~\ref{sec:results-shotnoise}), thus compounds with every step, and it is the dominant cost of advancing the state further in time.

\section{Conclusion} 
\label{sec:conclusion}

We measured the two-dimensional acoustic energy with QOSSLBM end to end, on simulators and on quantum processors, by reading only the superposition and ancilla registers instead of reconstructing the full field. The runs covered lattices
up to $128\times128$ on the noiseless simulator, up to $64\times64$ on hardware, and up to three time steps with dynamic circuits.
The shot-noise model holds both in theory and empirically. Without device noise it predicts the spread of $\hat{E}$ to $0.3\%$ with no free parameter, and on hardware it still accounts for the spread to within $4\%$. For the $\delta$ initial density, the shot cost does not depend on lattice size, and the two-qubit gate count less than doubles over a $256$-fold increase in lattice sites.
Device noise is the limiting factor. Every noisy backend underestimated the energy, in the direction of the fully depolarized state identified in Sec.~\ref{sec:noise}. The smallest bias, $-1.4\pm4.2\%$, came from Quantinuum H2-1, which needs the fewest two-qubit gates. On the superconducting processors the bias is about $-9\%$ on the $4\times4$ lattice and grows to between $-24\%$ and $-33\%$ on the largest lattices, far beyond shot noise. Dynamic-circuit time stepping runs on \textit{ibm\_boston} and the H2-Emulator, but the agreement with $E_{\mathrm{ref}}$ at $T=2$ and $3$ mainly reflects wide error bars. Post-selection compounds at every step: with the present embedding, $p_{s}$
falls by at least a factor of four per step, and the shot budget grows
accordingly.

Future work follows from these limits. The post-selection overhead is a
property of the current circuit embedding. Raising the overall success probability is therefore the main lever for longer evolutions, and ongoing work on this front is showing promise. Possible routes include unitarizing some of the step operators, oblivious amplitude amplification, and encodings beyond pure amplitudes. Furthermore, the observed bias calls for error mitigation, which was not applied here beyond Pauli twirling and dynamical decoupling on \textit{ibm\_boston}. The estimator is linear in the outcome probabilities and the direction of its bias is predictable, which makes it a natural candidate for most error mitigation approaches. Finally, the pipeline extends directly to subdomain energies $E(S)$, by also measuring part of the lattice register, and to other quadratic observables of the macroscopic fields.

\begin{acknowledgments}
We thank Quantinuum for access to quantum hardware credits through the Quantinuum Startup Partner Program.
We acknowledge the use of IBM Quantum Credits via the IBM Quantum Startups Program for this work. 
We also thank IQM for providing credits for access to IQM processors.
The views expressed are those of the authors and do not reflect the official policy or position of any of these providers.

V.L. acknowledges the support for this work by the Research Council of Finland (Flagship of Advanced Mathematics for Sensing Imaging and Modelling grant 359183)
\end{acknowledgments}

\bibliography{references}

\end{document}